\documentclass[conference]{IEEEtran}

\IEEEoverridecommandlockouts

\usepackage{cite}
\usepackage{amsmath,amssymb,amsfonts}
\usepackage{algorithm, algpseudocode}
\usepackage{graphicx}
\usepackage{textcomp}
\usepackage{xcolor}
\usepackage{multirow}
\usepackage{tabularray}
\usepackage{colortbl}
\usepackage{etoolbox}
\usepackage{makecell}
\usepackage{booktabs}
\def\BibTeX{{\rm B\kern-.05em{\sc i\kern-.025em b}\kern-.08em
    T\kern-.1667em\lower.7ex\hbox{E}\kern-.125emX}}
\AtBeginDocument{%
  \setlength{\abovedisplayskip}{4pt plus 1pt minus 1pt}
  \setlength{\belowdisplayskip}{4pt plus 1pt minus 1pt}
  \setlength{\abovedisplayshortskip}{2pt plus 1pt}
  \setlength{\belowdisplayshortskip}{2pt plus 1pt}
}
\let\oldthebibliography\thebibliography
\renewcommand{\thebibliography}[1]{\oldthebibliography{#1}\setlength{\itemsep}{0pt}}
\begin{document}
\makeatletter
\patchcmd{\end@abstract}{\@IEEEafterabstractspace}{}{}{}
\patchcmd{\maketitle}{}{}{}{}
\patchcmd{\maketitle}{}{}{}{}
\setlength{\textfloatsep}{10pt plus 1pt minus 2pt}
\makeatother
\title{Screening Generator Exposure to Oscillating Data Center Loads: A Power Fluctuation Distribution Metric and Its Validity Limits\\ \vspace{-0.1in}
\thanks{This work was supported by the US Department of Energy's Office of Electricity. The Pacific Northwest National Laboratory (PNNL) is operated by Battelle for the DOE under Contract DOE-AC05-76RL01830. \\Scripts are available at https://github.com/pnnl/LL-risk-assessment. Anthropic's Claude Opus 5.5 has been used for text editing and plotting simulation results.}
}
\author{\IEEEauthorblockN{Shuchismita Biswas, Antos C. Varghese, Sameer Nekkalapu, and Brett Ross}
\IEEEauthorblockA{\textit{Pacific Northwest National Laboratory} \\
Richland, USA \vspace{-0.2in}}}
\maketitle  
\begin{abstract}
Cyclic loads from hyperscale data centers training large language models can excite torsional oscillations that accumulate fatigue on generator shafts. To take appropriate monitoring and mitigation actions, utilities need efficient methods to identify the units most exposed to load-induced power fluctuations. Screening metrics proposed in prior work (e.g., unit interaction factor and current-gain-based load sharing) were developed for closed-loop subsynchronous interactions or assume radial connections, and can underestimate the impact on generators in meshed networks. This paper proposes the power fluctuation distribution metric (PFDM), a closed-form estimate of the share of a load’s active-power swing absorbed by synchronous generators in a meshed network. PFDM can be computed from a solved planning case using standard functions available in most commercial positive-sequence simulation platforms, which makes it practical for utility use. Validation against phasor-domain and EMT simulations on the IEEE 39-bus and WECC 240-bus systems shows that PFDM identifies generators most affected by oscillating data center loads and accurately predicts each unit’s share of the power swing.
\end{abstract}

\begin{IEEEkeywords}
Data center, forced oscillation, shaft fatigue
\end{IEEEkeywords}
\vspace{-0.1in}

\section{Introduction}
\label{section:Introduction}
Processors in hyperscale super intelligence model training facilities alternate between compute and communication phases in synchrony, leading to periodic power swings~\cite{Power_Stabilization, NERC_LLTF_WP1}. Such rapid power fluctuations introduce forced oscillations. Slow cycling leads to low-frequency oscillations ($<2$~Hz) that can excite inter-area modes~\cite{Rattle_Report, TD_LDDL_Paper}, while higher-frequency components can interact with control loops, network elements, and generator shaft torsional modes~\cite{NERC_LLTF_WP1}. The potential of data center power swings causing generator shaft fatigue has raised particular concern, leading to several studies examining how persistent forcing from cyclic loads impacts generators \cite{hossain2026limiting,epri-ai,chatterjee2026assessing, zakkia2026assessment, tang2026dc}.

Risk has been examined in several ways. Plant-level electromagnetic transient (EMT) simulations have studied the impact of persistent forcing on shaft torques using data from the original equipment manufacturer (OEM)~\cite{zakkia2026assessment}. Coupled small-signal frameworks have been used to derive transfer functions between data center power fluctuations and torque on shaft sections, yielding a method to set frequency-dependent limits \cite{tang2026dc}. These approaches require detailed network and generator shaft models, which may not be readily available to utility engineers conducting risk assessment studies in response to load interconnection requests. Without accurate parameters, model-based approaches can lead to incorrect conclusions. Utilities therefore need approximate screening methods that can identify which units will absorb a large share of a nearby load’s power swing, so that the owners and OEMs of those units can be engaged for data collection and further analyses. Because the frequency content of training workloads shifts as model architectures change over a facility’s life, the screening should be valid over a range of plausible forcing frequencies.

Several screening approaches have been proposed in prior work. The unit interaction factor (UIF), a metric originally formulated to quantify the likelihood of subsynchronous torsional/control in-teractions, has been utilized in \cite{zakkia2026assessment}, although the authors note that data center-specific UIF thresholds have not yet been agreed on. UIF describes a closed loop in which converter controls respond to shaft motion and vice versa. Data-center load fluctuations, in contrast, are not influenced by shaft behavior. Further, \cite{zakkia2026assessment} uses the radial form of UIF, which may be inaccurate in meshed networks~\cite{cigre_tb909}. A short-circuit-based load sharing metric with the same radiality assumption appears in \cite{epri-ai}. The algebraic interaction factor of~\cite{hossain2026limiting} avoids that assumption but requires a separate power-flow solution for each perturbed load location, which is costly in large cases. 

This paper proposes the power fluctuation distribution metric (PFDM), a closed-form measure of how a load’s power fluctuations are shared among generators in a meshed network. PFDM provides a direct estimation of active power swings that drive generator shaft torques. It is computed from phasor-domain planning models, using one solved base case and a single sparse matrix factorization, requiring no further power-flow solutions or dynamic simulations. Computations use only standard features of commercial platforms like Siemens PTI PSS/E -- making a PFDM-based approach simple to apply and computationally efficient. Positive sequence phasor domain~(PSPD) and EMT simulations on the IEEE 39-bus~\cite{athay1979practical} and WECC 240-bus \cite{yuan2020developing} test systems illustrate the performance of PFDM. 

The remaining paper is organized as follows. Section \ref{sec:prelim} reviews screening metrics proposed in prior work. Section~\ref{sec:method} formulates the PFDM and  Section \ref{sec:results} illustrates its performance using PSPD and EMT simulations. Section \ref{sec:conclusion} outlines future research avenues and concludes this paper.

\vspace{-0.05in}
\section{Existing Screening Metrics} \label{sec:prelim}\vspace{-0.02in}
A substantial body of prior work has developed metrics to screen for subsynchronous interaction risk~\cite{piwko1982hvdc,cigre_tb909}. With rapid data center growth, there is industry interest in examining~if these metrics can be repurposed to analyze risk from data center oscillations. Some of these metrics are discussed~next. 
\vspace{-0.05in}
\subsection {Unit Interaction Factor (UIF)}
\vspace{-0.02in}
UIF was originally proposed to identify where subsynchronous torsional interactions between generators and HVDC commutator controls were likely \cite{piwko1982hvdc}. It has since been generalized to screen for risk of subsynchronous control interactions among generators and converters. Mathematically,
\begin{equation}
\mathrm{UIF} = \frac{\mathrm{MVA}_{\mathrm{HVDC}}}{\mathrm{MVA}_{\mathrm{Gen}}}
\left(1 - \frac{SC_{\mathrm{Gout}}}{SC_{\mathrm{Gin}}}\right)^{2},
\label{eq:uif}
\end{equation} 
where the MVA terms denote the ratings of the HVDC and generators under study. The terms $SC_{\mathrm{Gin}}$ and $SC_{\mathrm{Gout}}$ indicate the system short-circuit strength at the HVDC commutating bus with and without the generator under study in service, respectively. The UIF captures two physically meaningful quantities: the electrical proximity between the generator and source of oscillatory excitation, and their relative size. In UIF computations, an empirical threshold of 0.1 is used to determine when detailed simulations are required to study the risk of subsynchronous interactions. The expression in~\eqref{eq:uif} holds for radial networks, and a generalized formula for meshed networks is provided in \cite{cigre_tb909}.   

As previously mentioned, UIF was formulated for subsynchronous torsional interaction, a closed-loop phenomenon where converter controls respond to the shaft-torque perturbations they cause. Forced oscillations from synchronized computing loads are open-loop, i.e., the data center’s power draw does not respond to shaft torque variation. UIF’s squared term reflects both directions of the closed loop, and hence does not accurately describe how a load’s power fluctuation is shared among generators.
\vspace{-0.05in}
\subsection{Current Gain Based Load Sharing Metric (CLS)} \label{sec:current}
A recent EPRI report uses the term $(1 - SC_{\mathrm{Gout}}/SC_{\mathrm{Gin}})$ from the UIF expression as a current-sharing metric for load-induced oscillations~\cite{epri-ai}. Dropping the square exponent reflects the lack of a feedback path from shaft torque to IT equipment power consumption. PSPD simulations on a small system show that CLS estimates, with reasonable accuracy, how a load’s power fluctuation is shared among nearby units. The metric needs only a power-flow case and the fault-analysis module of tools such as PSS/E, and dynamic simulations are not needed. However, the formulation assumes a radial connection between load and generator, which may not hold in meshed networks.
\vspace{-0.05in}
\section{Methodology}\label{sec:method} \vspace{-0.05in}
A screening metric must estimate each generator’s share of a load’s power fluctuation, which sets the electrical torque on its shaft. This section derives that share (the PFDM) and relates it to the metrics discussed in Section~\ref{sec:prelim}.
\vspace{-0.05in}
\subsection{Power Fluctuation Distribution Metric}
A data center at bus $n$ draws $P_n(t) = P_{n0} + \Delta P(t)$, with $\Delta P$
periodic at frequency $f$. Its controls do not respond to grid quantities at $f$,
so it acts as a current source $i = P\,v/|v|^{2}$. Above a few Hz, the rotor
angles are not appreciably impacted, and each synchronous machine $m$ appears to the oscillation as
a fixed internal voltage behind $Z''_m = R_a + jX''_d$ ($R_a$: armature resistance, $X''_d$: subtransient reactance). Loads and shunts are
constant admittances at their power-flow values.

Let $\mathbf{Y}_{\mathrm{aug}}$ be the network admittance matrix with
$y_m = 1/Z''_m$ added as a shunt at each machine terminal, and
$\mathbf{Z} = \mathbf{Y}_{\mathrm{aug}}^{-1}$. A current $\Delta I$ drawn at bus $n$
changes the voltage at bus $m$ by $-Z_{mn}\Delta I$ and the current supplied by
machine $m$ by $y_m Z_{mn}\Delta I$. The current share of machine $m$ is:
\begin{align}
c_m = y_m Z_{mn}.
\label{eq:pfdm}
\end{align}
$|c_m|$ is the fraction of the swing current machine $m$ supplies, and its angle
$\theta_c$ is the angle of that current relative to the load's swing current.
The swing current through $Z''_m$ also affects the terminal voltage. Using $V_m$, $I_m$, $V_n$ from the base power
flow, the power share per unit of load swing becomes:
\begin{align}
\Delta I_m = c_m\frac{V_n}{|V_n|^2},\ \
\Delta V_m = -Z''_m\Delta I_m,\notag\\
s_m = \mathrm{Re}\{V_m\overline{\Delta I_m} + \Delta V_m\overline{I_m}\}.
\label{eq:corr}
\end{align}
Here, $\overline{(\cdot)}$ denotes the complex conjugate. The term $s_m$ is the proposed PFDM. Using $V_m = |V_m|\angle\delta_m$ and $V_n = |V_n|\angle\delta_n$, the first term in \eqref{eq:corr} is:
\begin{equation}
\mathrm{Re}\{V_m\overline{\Delta I_m}\} = |c_m|\,\frac{|V_m|}{|V_n|}
\cos(\delta_m - \delta_n - \theta_c).
\label{eq:cos}
\end{equation}
When the swing current is aligned with
the unit's terminal voltage, the cosine term in \eqref{eq:cos} is near $1$. The second term of \eqref{eq:corr} grows with the unit's loading and electrical distance from the load. The
imaginary counterpart of \eqref{eq:corr} approximates the unit's reactive power variation and can flag units exposed to potential voltage swings. For flat voltage profiles and lightly loaded units, $s_m$ reduces approximately to the $|c_m|$ term in~\eqref{eq:pfdm}. 

PFDM computation does not require re-solving the power flow and can be implemented using standard features of commercial simulators; a PSS/E Python API-based implementation is publicly available in PNNL's RATLLE GitHub repository~\cite{Rattle_Report}. Since PFDM is computed directly from a steady-state PSPD case file, many candidate load locations can be screened at a fraction of the cost of time-domain simulation.

\subsection{Relationship with Other Screening Metrics}
If the generator and load under study are radially connected, then the CLS metric in Section \ref{sec:current} is equivalent to $|c_m|$, and UIF is  $\frac{\mathrm{MVA}_{\mathrm{HVDC}}}{\mathrm{MVA}_{\mathrm{Gen}}}|c_m|^2$. In a meshed network, part of the load swing reaches the unit along parallel
paths. The radial forms of CLS and UIF miss contribution from parallel paths and thus underestimate power fluctuations seen at generator terminals. 


The discussed metrics, including PFDM, share some limitations. First, they assume rotor angles are nearly fixed, which holds above $\sim$2–3~Hz. At lower frequencies, electromechan-ical dynamics redistribute the swing, and distant units can be strongly affected~\cite{TD_LDDL_Paper}. Second, they ignore network resonance due to series compensation, etc. Third, they apply only to synchronous machines. If a large cluster of inverter-based res-ources (IBR) with frequency/voltage-responsive controls exists near a data center, then these metrics may not be adequate.
\vspace{-0.05in}
\subsection{Screening Workflow}
\begin{figure}
    \centering
    \includegraphics[width=0.75\linewidth]{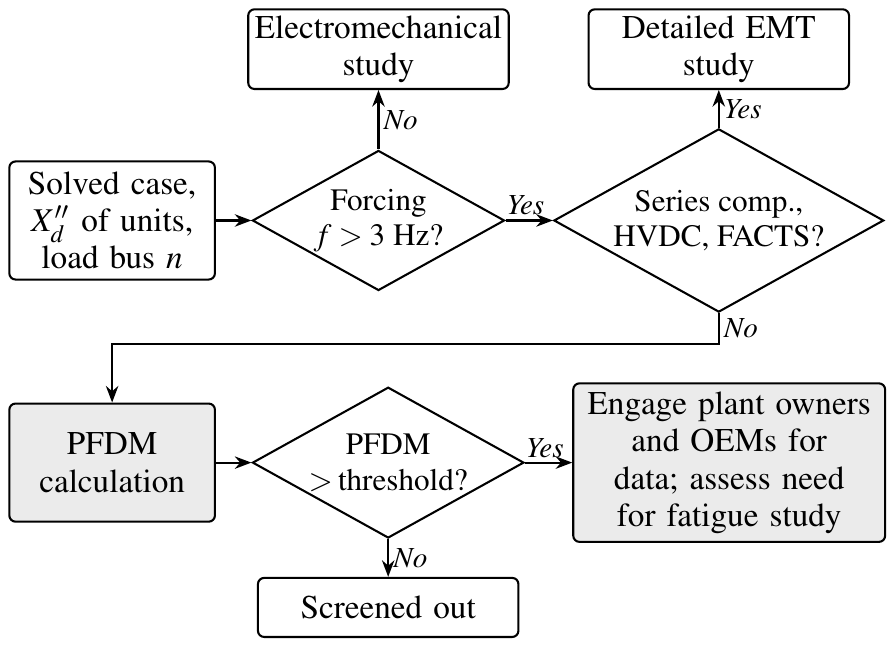}
    \caption{Utility workflow illustrating PFDM-based screening}
    \label{fig:screening_workflow}
    \vspace{-0.1in}
\end{figure}

Fig.~\ref{fig:screening_workflow} shows how a utility can use PFDM to identify units exposed to shaft fatigue risk from a data center’s power fluc-tuations. Oscillations below 3~Hz are referred to electromechanical studies, as rotor dynamics dominate behavior at low frequencies. If series compensation, HVDC, or FACTS devices are electrically close to the load, subsynchronous resonance with the network is possible, and detailed EMT studies are needed. Otherwise, PFDM is computed for generators from the planning case (within a specified distance from the load bus), and the expected swing at each unit is compared with a threshold. Units above the threshold are flagged, and their owners and OEMs are engaged to perform fatigue assessment. The outcome can inform whether the data center needs performance limits, if the plant should increase monitoring or adjust maintenance, or if other mitigation is warranted.
\vspace{-0.05in}
\section{Results} \label{sec:results}
This section tests how accurately the PFDM predicts how an oscillating load’s power swing is shared among synchronous generators using the IEEE 39-bus~\cite{athay1979practical} and 240-bus WECC test systems~\cite{yuan2020developing}. PSPD and EMT simulations are run on PSS/E and PSCAD, respectively. Finally, a single-machine PSCAD model with a frequency-dependent line is used to check whether conclusions differ with the line model used.
\subsection{Observations in the IEEE 39-bus Test System}\label{sec:ieee39}
\begin{figure}
    \centering
    \includegraphics[trim={0 10 0 0}, clip,width=\linewidth]{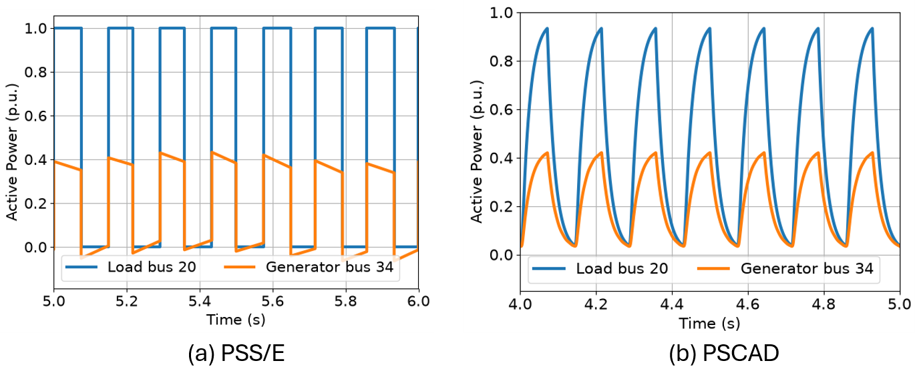}
    \caption{Active power oscillations at data center load (bus 20) and generator output(bus 34). Pre-oscillation generator output has been subtracted for ease of visual comparison.}
    \label{fig:sim}
    \vspace{-0.1in}
\end{figure}
\begin{figure}
    \centering
    \includegraphics[trim={0 7 0 0}, clip,width=0.9\linewidth]{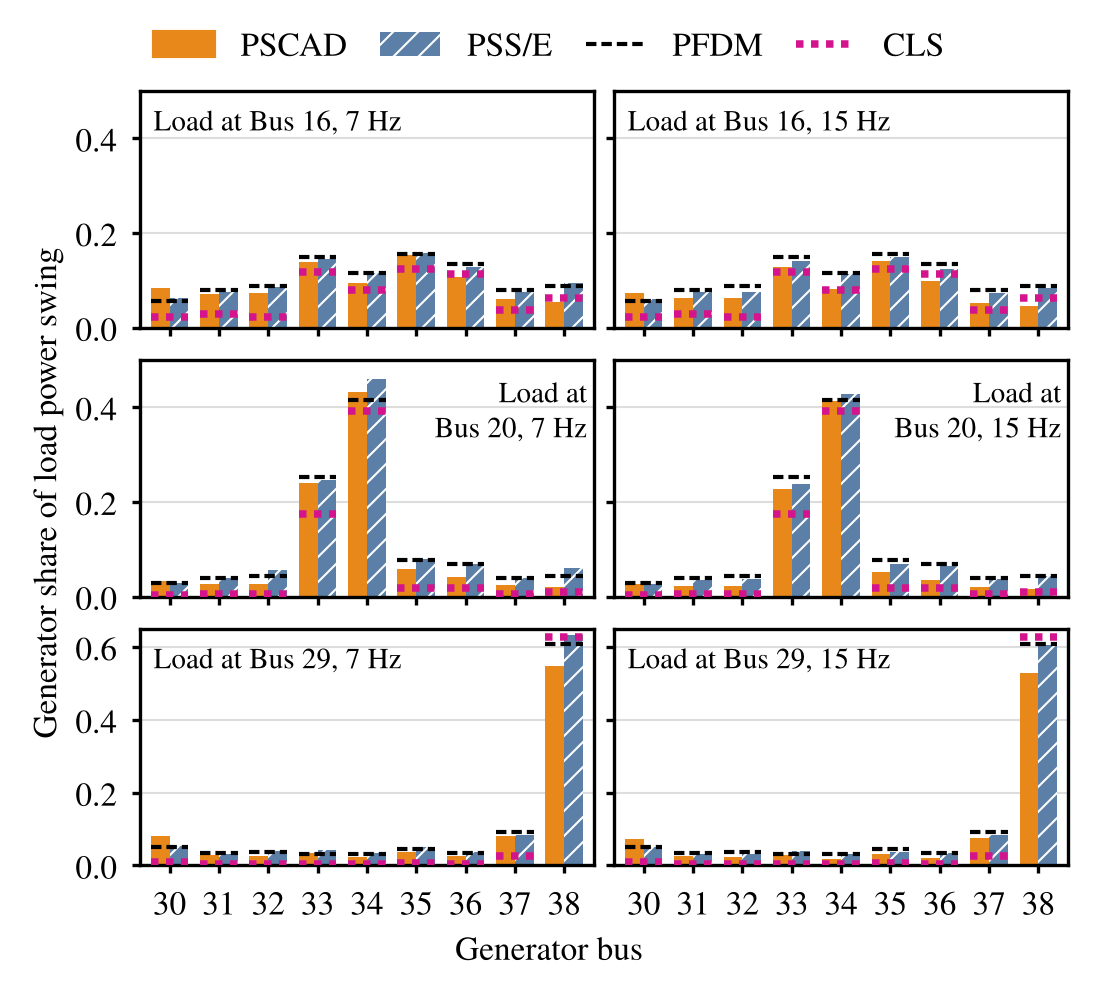}
    \caption{Generator active power fluctuations as a ratio of load swings: comparing PSPD and EMT simulation results with PFDM and CLS predictions.}
    \label{fig:pfdm_39}
    \vspace{-0.15in}
\end{figure}

\begin{figure*}
     \centering
    \includegraphics[width=0.93\linewidth]{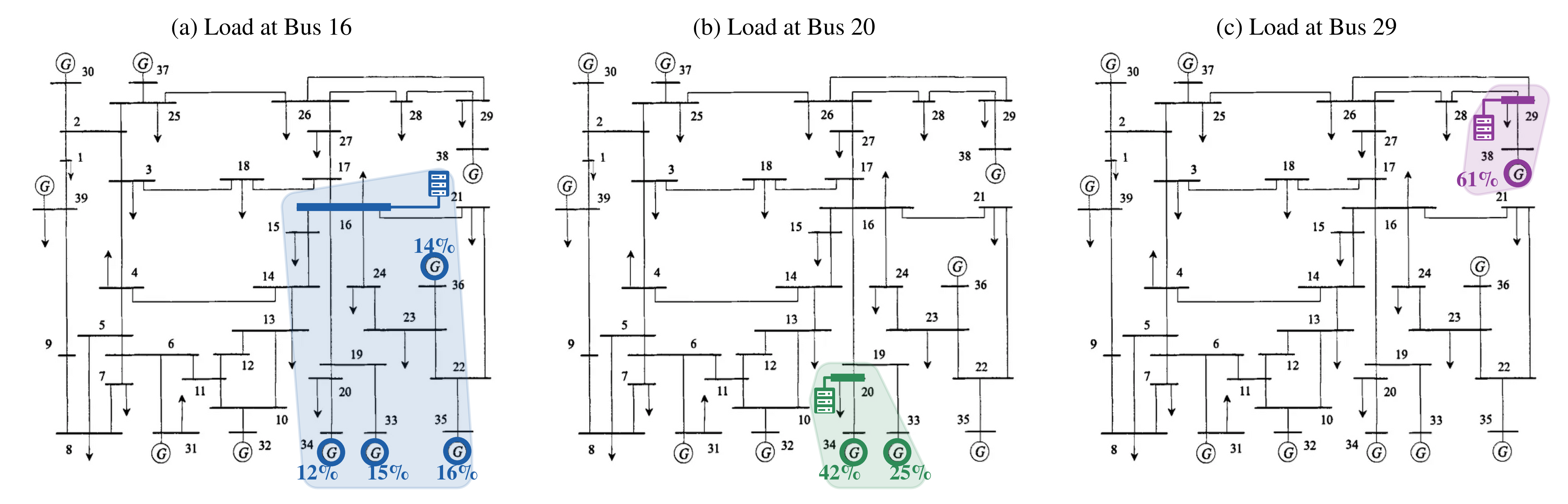}
    \caption{Power swing sharing among generators in the IEEE 39-bus test system based on load location}
    \vspace{-0.1in}
    \label{fig:39_map}
\end{figure*}

The IEEE 39-bus system is modeled in both PSPD and EMT tools, with an oscillating load placed at bus 16, 20, or 29, one location at a time. In PSPD simulations, transmission lines are represented by PI-section models. In EMT, they use the Bergeron model, a travelling-wave line model that distributes the line inductance and capacitance along its length and keeps the resistance lumped \cite{dommel1969digital}. Like PI sections, the Bergeron model is accurate at the fundamental frequency. Line impedance at other frequencies is also represented, but losses stay fixed at their fundamental-frequency values.

At each load location, oscillations are applied at 7 and 15~Hz. PSPD simulations use PNNL’s open-source RATLLE tool~\cite{Rattle_Report}, and EMT simulations use PNNL’s dynamic modeling library (DML) oscillation functionality \cite{ross2026electromagnetic}. In all six scena-rios, the PSPD and EMT tools produce similar generator power swings (see Fig. \ref{fig:sim}). The waveforms at the oscillation source look different because, in the EMT model, load variations are injected behind a UPS, which smooths them slightly.

\subsubsection{Comparing PFDM predictions against simulations} For each oscillation cycle, the peak-to-peak active power swing is computed as the difference between the cycle’s maximum and minimum values. The ratio of each generator’s maximum swing to the load’s swing is then compared against the PFDM predictions. As Fig. \ref{fig:pfdm_39} shows, the generator power swings from both PSPD and EMT closely match PFDM. Median pred-iction errors are 0.005 and 0.016 against PSS/E and PSCAD, respectively. When the oscillating load is at bus 20 or 29, one strongly coupled generator absorbs most of the swing. When it is at bus 16, the swing is spread across several generators, and four units experience more than 10\% of the power fluctuations. Fig. \ref{fig:39_map} maps these generators for each load location. Swing amplitudes are slightly lower at 15 Hz than at 7 Hz, but the generators rank in the same order at both frequencies.


\definecolor{hlcell}{RGB}{255,236,204}   
\newcommand{\hb}[1]{\cellcolor{hlcell}\textbf{#1}}

\begin{table}[!t]
\caption{Generator shares of load variation in the IEEE 39-bus system}
\label{tab:ieee39} 
\centering\footnotesize
\setlength{\tabcolsep}{2.2pt}
\resizebox{\columnwidth}{!}{%
\begin{tabular}{@{}c ccc ccc ccc@{}}
\toprule
 & \multicolumn{3}{c}{Load at Bus 20} & \multicolumn{3}{c}{Load at Bus 29} & \multicolumn{3}{c}{Load at Bus 16}\\
\cmidrule(lr){2-4}\cmidrule(lr){5-7}\cmidrule(l){8-10}
Gen & PFDM & CLS & UIF$\times 10^3$ & PFDM & CLS & UIF$\times 10^3$ & PFDM & CLS & UIF$\times10^3$\\
\midrule
30 & 0.028 & 0.003 & 0.003 & 0.050 & 0.009 & 0.027 & 0.057 & 0.022 & 0.16\\
31 & 0.039 & 0.005 & 0.004 & 0.034 & 0.004 & 0.002 & 0.080 & 0.036 & 0.22\\
32 & 0.044 & 0.006 & 0.005 & 0.036 & 0.004 & 0.002 & 0.088 & 0.046 & 0.28\\
33 & \hb{0.252} & \hb{0.175} & \hb{4.4} & 0.043 & 0.005 & 0.004 & \hb{0.150} & \hb{0.117} & \hb{2.0}\\
34 & \hb{0.416} & \hb{0.392} & \hb{25} & 0.032 & 0.003 & 0.002 & \hb{0.116} & \hb{0.080} & \hb{1.1}\\
35 & 0.078 & 0.019 & 0.044 & 0.045 & 0.006 & 0.004 & \hb{0.155} & \hb{0.124} & \hb{1.9}\\
36 & 0.068 & 0.017 & 0.043 & 0.039 & 0.005 & 0.004 & \hb{0.135} & \hb{0.113} & \hb{1.9}\\
37 & 0.039 & 0.005 & 0.004 & 0.091 & 0.027 & 0.11 & 0.079 & 0.038 & 0.22\\
38 & 0.044 & 0.009 & 0.007 & \hb{0.609} & \hb{0.627} & \hb{34} & 0.088 & 0.063 & 0.35\\
\bottomrule
\end{tabular}%
}
\vspace{-0.15in}
\end{table}

\subsubsection{Comparing Screening Metrics}
Having validated the PFDM values against time-domain simulations, we next compare them with the UIF and CLS metrics described in Section~\ref{sec:prelim}. Table~\ref{tab:ieee39} lists all three metrics at each generator for the three load locations, and Fig.~\ref{fig:pfdm_39} overlays the CLS values on the simulated and PFDM-predicted power sharing. The UIF is computed assuming an oscillation amplitude of 100~MW, which takes the place of the $\mathrm{MVA}_{\mathrm{HVDC}}$ term in \eqref{eq:uif}. PFDM and CLS values are rounded to three decimal places, and for each load location, the generators with the largest power swings are highlighted.
Several conclusions can be drawn here -- first, all three metrics identify the same set of most-affected generators at each load location, although their exact ordering differs. Second, the UIF alone would not flag any of these units for further study: its largest value, $3.4\times10^{-2}$ for generator 38 with the load at bus 29, is well below the commonly used screening threshold of 0.1, even though that generator absorbs about 60\% of the injected load swing. The oscillation size would have to be $\sim$300 MW, causing a $\sim$180 MW power swing at generator 38 for the UIF value to cross 0.1. Third, only the PFDM accurately predicts the size of the expected swings. CLS and PFDM values are close for the single most affected generator at each location, but they diverge as a generator's share of the load swing decreases, with CLS consistently underestimating the smaller shares (Fig.~\ref{fig:pfdm_39}).

Knowing what fraction of the load swing each generator absorbs allows a quick assessment of the potential shaft stress. Given a data center's size and interconnection point, a system operator can identify which generators are likely to see power swings above a MW threshold, without dynamic simulations. The operator can then work with the generator owners to characterize torsional modes of concern and issue operating guidance to the data center. The same information also supports post-commissioning monitoring: flagged generators can track plant-level measurements to see whether load oscillations are having a noticeable impact. Utilities and data center operators can then modify operating requirements accordingly.

\subsection{Observations in the WECC 240-bus Test System}
\begin{figure}[t]
\centering
\vspace{2pt}
\includegraphics[width=\columnwidth]{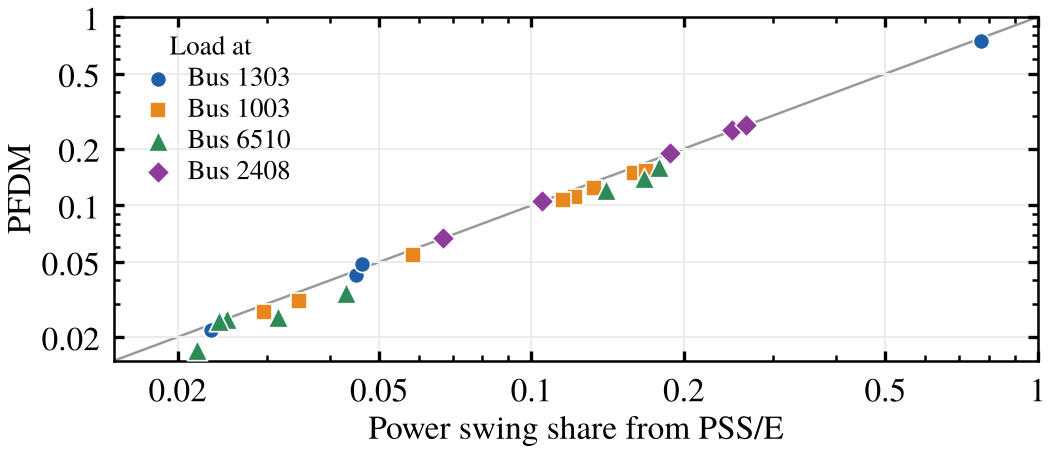}
\caption{Scatter plot (log scale) of PFDM prediction vs. share of load swing absorbed by synchronous generators observed in PSS/E simulations of the WECC 240-bus system. Only generators with $>2\%$ power share are plotted.}
\label{fig:wecc}
\vspace{-0.1in}
\end{figure}
The reduced WECC 240-bus system was used to test PFDM on a
larger meshed network with aggregated plants. Having established that PSPD and EMT simulations agree in the 39-bus system, studies on the larger 240-bus system used PSPD simulations only. Four load buses were chosen to
capture different power sharing patterns: 1303 (H Allen, 345~kV), 1003 (Four
Corners, 230~kV), 6510 (Ben Lomond, 230~kV) and 2408 (Mesa Cal, 230~kV).
At each location, a 100~MW square-wave oscillation was injected at 5 and 8~Hz. Generator power sharing at both frequencies was identical, as
expected from the algebraic network solution in the phasor domain. Oscillations from bus 1303 were largely absorbed by one generator (77\% of the power swing), while oscillations from the other buses were more evenly distributed (4-5 units absorbed more than 10\% of the load swing).

Fig.~\ref{fig:wecc} compares the simulated share of the load swing absorbed by each generator with PFDM computed from the base case. Loads are represented as constant admittance, and IBRs are omitted (assuming grid-following behavior, significant power sharing is not expected). As the figure shows, PFDM successfully identifies the impacted units and their power shares. For units absorbing at least 5\% of the load swing, median prediction error is 0.01 (about 1 MW per 100 MW of swing), and the highest error is 0.029. 
 In the simulated scenarios, IBR units carried at most 1.2\% of the load variation. 


The UIF and CLS metrics perform poorly on this system. CLS predicts 0.01--0.09 power shares for the units near buses 1003 and 6510. Simulations, however, show that these units carry 0.12--0.18 of the load swings. In this meshed network, a large part of the swing reaches these units through parallel paths that a radial metric does not account for.  Given the large size of the aggregated units in this system, the UIF stays below 0.007 at every unit, much below the 0.1 screening threshold, even for the unit that absorbs 77\% of the swing at bus 1303.

\vspace{-0.05in}
\subsection{Sensitivity to the Line Model}
The Bergeron model used in Section \ref{sec:ieee39} fixes line resistance and inductance at their fundamental frequency (60~Hz), and does not capture their variation with frequency due to skin effect and earth return. If these effects were significant, a generator's share of the load swing would vary with the forcing frequency, unlike the observations in Section \ref{sec:ieee39}. To check this, a small system was simulated in PSCAD with the frequency-dependent line characteristics modeled explicitly.

The test system has the multi-mass model of a single turbine-generator, based on the IEEE first benchmark model~\cite{ieee1977first} (torsional modes at 15.7 and 25.6~Hz), connected to an oscillating load through a 100~km line. The line is represented using PSCAD's frequency-dependent (phase) model~\cite{morched1999universal}. Square-wave load variations were applied at frequencies from 5 to 50~Hz. At each frequency, the fundamental-frequency component of the generator's observed power swing was divided by that of the load (Table~\ref{tab:freq}).

\begin{table}[!t]
\caption{Generator share of load power swing vs.\ forcing frequency }
\label{tab:freq}
\centering\footnotesize
\setlength{\tabcolsep}{4pt}
\begin{tabular}{@{}lcccccc@{}}
\toprule
Frequency (Hz) & 5 & 7 & 10 & 15$^*$ & 25$^*$ & 50\\
\midrule
Power Share & 0.141 & 0.134 & 0.131 & 0.116 & 0.128 & 0.137\\
Relative Phase (deg) & $0$ & $-1.4$ & $-2.7$ & $-4.7$ & $-5.6$ & $-12.3$\\
\bottomrule
\multicolumn{7}{@{}l}{\scriptsize $^*$Near generator torsional modes at 15.7 and 25.6~Hz.}
\end{tabular}\vspace{-0.1in}
\end{table}

Even with the line's frequency dependence modeled explicitly, the generator's power share did not significantly vary with forcing frequency. Away from the generator's torsional modes, the power share stays within about $\pm4\%$ of 0.135 between 5 and 50~Hz, with no decrease as frequency rises. The two lower values, at 15 and 25~Hz, occur next to the shaft modes, where part of the forcing goes into shaft motion rather than electrical power. The phase between the generator and load power swings is observed to decrease approximately linearly with forcing frequency (expressed relative to the phase in the 5 Hz case).  Repeating the runs with swings five to seven times smaller yielded the same values for generator power share to within 0.001, so the power sharing does not vary with load swing size. These results support PFDM's suitability as a frequency-independent screening metric: a generator’s risk exposure to impact from a data center’s load fluctuations can be estimated from the steady-state positive sequence planning model without explicit knowledge of the workload profile.


\section{Conclusion} \label{sec:conclusion}\vspace{-0.02in}
This paper proposes the power fluctuation distribution metric (PFDM), a closed-form estimate of how high-frequency load swings from data centers are shared among synchronous generators. PFDM leverages standard features of commercial phasor-domain simulators and the information available in a solved power-flow case, requiring no model changes or dynamic simulations. Utility planners can thus quickly identify units that may accumulate shaft fatigue from persistent cyclic loads,  warranting detailed study and coordination with plant owners, data-center developers, and turbine OEMs. EMT and phasor-domain simulations on benchmark systems show that PFDM estimates each generator’s share of the swing more accurately than existing metrics like UIF and current sharing.

PFDM rests on assumptions that limit its accuracy: (a)~at low forcing frequencies, rotor dynamics rather than the network determine how the swing is shared,~and (b) resonance with network elements such as series compensation is not rep-resented. In its current form, PFDM also neglects contribution from IBRs. Future work will develop comparable screening metrics accounting for IBRs and compare PFDM-based fatigue estimates with time-domain simulation.
\vspace{-0.05in}
\bibliography{reference.bib,LEL}

@inproceedings{yuan2020developing,
  title={Developing a reduced 240-bus {WECC} dynamic model for frequency response study of high renewable integration},
  author={Yuan, Haoyu and Biswas, Reetam Sen and Tan, Jin and Zhang, Yingchen},
  booktitle={Proc. IEEE PES T\&D},
  pages={1--5},
  year={2020},
}

@misc{NERC_LLTF_WP1,
    
    title = {Characteristics and Risks of Emerging Large Loads},
    author  = {NERC},
    month = jul,
    year  ={2025}
}

@misc{Power_Stabilization,
      title={Power Stabilization for {AI} Training Data centers}, 
      author={Choukse, E. and others},
      year={2025},
      eprint={2508.14318},
      archivePrefix={arXiv},
      primaryClass={cs.AR},
      url={https://arxiv.org/abs/2508.14318}, 
}

@misc{Rattle_Report,
  author       = {Biswas, Shuchismita and others},
  title        = {A Methodology to Evaluate the Grid Reliability Impact of Oscillations Induced by Large Loads},
  institution  = {PNNL, Richland, WA },
  doi          = {10.2172/3422382},

  place        = {United States},
  year         = {2026},
  month        = jun}

@article{chatterjee2026assessing,
  title={Assessing Risks of Hydro-Generator Shaft Fatigue from Data Center Load Oscillations},
  author={Chatterjee, Kaustav and others},
  journal={arXiv preprint 2607.14412},
  year={2026}
}

@article{hossain2026limiting,
  title={Limiting the Impact of {AI} Data Centers on Fatigue Life of Thermal Turbine Generators in the Grid: A Frequency-Domain Approach},
  author={Hossain, Fiaz and others},
  journal={arXiv preprint arXiv:2605.01173},
  year={2026}
}

@article{athay1979practical,
  author  = {Athay, T. and Podmore, R. and Virmani, S.},
  title   = {A Practical Method for the Direct Analysis of Transient Stability},
  journal = {IEEE Trans. Power Apparatus and Systems},
  volume  = {98},
  number  = {2},
  pages   = {573--584},
  month   = mar,
  year    = {1979},
  doi     = {10.1109/TPAS.1979.319407}
}

@article{ieee1977first,
  author  = {{IEEE Subsynchronous Resonance Task Force}},
  title   = {First Benchmark Model for Computer Simulation of Subsynchronous Resonance},
  journal = {IEEE Trans. Power Apparatus and Systems},
  volume  = {96},
  number  = {5},
  pages   = {1565--1572},
  month   = sep,
  year    = {1977},
  doi     = {10.1109/T-PAS.1977.32485}
}

@article{morched1999universal,
  author  = {Morched, A. and other},
  title   = {A Universal Model for Accurate Calculation of Electromagnetic
             Transients on Overhead Lines and Underground Cables},
  journal = {IEEE Trans. Power Delivery},
  volume  = {14},
  number  = {3},
  pages   = {1032--1038},
  month   = jul,
  year    = {1999},
  doi     = {10.1109/61.772350}
}

@misc{ross2026electromagnetic,
  title={Electromagnetic transient modeling of large data centers for grid-level studies},
  author={Ross, Brett  and Follum, James },
  year={2026},
  institution={PNNL, Richland, WA }
}

@article{dommel1969digital,
  author  = {Dommel, H. W.},
  title   = {Digital Computer Solution of Electromagnetic Transients in
             Single- and Multiphase Networks},
  journal = {IEEE Trans. Power Apparatus and Systems},
  volume  = {88},
  number  = {4},
  pages   = {388--399},
  month   = apr,
  year    = {1969},
  doi     = {10.1109/TPAS.1969.292459}
}

@article{tang2026dc,
  title={{DC-TORQ}: Fast Assessment of Data Center-Induced Generator Torsional Oscillation Risk Quantification},
  author={Tang, Yingyi and others},
  journal={arXiv preprint arXiv:2610.22572},
  year={2026}
}

@article{piwko1982hvdc,
  author  = {Piwko, R. J. and Larsen, E. V.},
  title   = {{HVDC} System Control for Damping of Subsynchronous Oscillations},
  journal = {IEEE Trans. Power Apparatus and Systems},
  volume  = {101},
  number  = {7},
  pages   = {2203--2211},
  month   = jul,
  year    = {1982},
  doi     = {10.1109/TPAS.1982.317492}
}

@misc{cigre_tb909,
    author = {{CIGRE JWG C4/B4.52}},
    title = "{TB} 909: Guidelines for Subsynchronous Oscillation Studies in Power Electronics
Dominated Power Systems",
    institution = {} ,
    year = 2023
}

@techreport{epri-ai,
    author ={},
    title = {Managing Oscillating Load Impacts from Data Centers on Synchronous Machines},
    institution = {EPRI},
    year = 2026,
    month=jul
}

@article{zakkia2026assessment,
  title={Assessment of Generator Shaft Torsional Fatigue Due to {AI} Data Center Load Variability},
  author={Zakkia, Novan and others},
  year={2026}
}

@INPROCEEDINGS{TD_LDDL_Paper,
  author={Biswas, Shuchismita and others},
  booktitle={Proc. IEEE PES T\&D}, 
  title={Evaluating the Risk to Bulk Power System Reliability from Large Load Induced Oscillations}, 
  year={2026},
  doi={10.1109/TD48022.2026.11562229}}
\bibliographystyle{IEEEtran}
\end{document}